\documentclass[final, a4paper, 10pt,twocolumn]{IEEEtran}

\usepackage{import}
\usepackage{url}
\usepackage[T1]{fontenc}
\usepackage[utf8]{inputenc}
\usepackage{textcomp}
\usepackage{bm}
\usepackage{graphicx}
\usepackage{booktabs}
\usepackage[normalem]{ulem}
\usepackage{cite}
\usepackage{amsmath,amssymb,amsfonts,mathtools}

\usepackage{balance}
\usepackage[table]{xcolor}

\usepackage{xcolor}

\usepackage{hyperref}
\hypersetup{colorlinks=true,linkcolor=black,urlcolor=black,}

\usepackage[acronym,style=super,nogroupskip,nonumberlist]{glossaries-extra}
\setabbreviationstyle[acronym]{long-short}
\newacronym{PLS}{PLS}{physical~layer~security}
\newacronym{DRL}{DRL}{deep~reinforcement~learning}
\newacronym{GNN}{GNN}{graph~neural~network}
\newacronym{RIS}{RIS}{reconfigurable~intelligent~surface}
\newacronym{IIoT}{IIoT}{industrial~internet~of~things}
\newacronym{LIS}{LIS}{large~intelligent~surface}
\newacronym{DQN}{DQN}{deep~Q-learning}
\newacronym{EM}{EM}{electromagnetic}
\newacronym{ARIS}{ARIS}{aerial~RIS}
\newacronym{RL}{RL}{reinforcement~learning}
\newacronym{DDPG}{DDPG}{deep~deterministic~policy~gradient}
\newacronym{DPG}{DPG}{deterministic~policy~gradient}
\newacronym{QoS}{QoS}{quality~of~service}
\newacronym{MIMO}{MIMO}{multiple-input~multiple-output}
\newacronym{SIMO}{SIMO}{single-input~multiple-output}
\newacronym{SISO}{SISO}{single-input~single-output}
\newacronym{MISO}{MISO}{multiple-input~single-output}
\newacronym{RF}{RF}{radio~frequency}
\newacronym{ML}{ML}{machine~learning}
\newacronym{OWC}{OWC}{optical~wireless~communication}
\newacronym{KPIs}{KPIs}{key~performance~indicators}
\newacronym{5G}{5G}{fifth~generation}
\newacronym{6G}{6G}{sixth~generation}
\newacronym{EE}{EE}{energy~efficiency}
\newacronym{PNSC}{PNSC}{probability~of~non-zero~secrecy~capacity}
\newacronym{SCA}{SCA}{successive~convex~approximation}
\newacronym{BCD}{BCD}{block~coordinate~descent}
\newacronym{AO}{AO}{alternating~optimization}
\newacronym{LPWAN}{LPWAN}{low~power~wide~area~network}
\newacronym{SOP}{SOP}{secrecy~outage~probability}
\newacronym{SINR}{SINR}{signal-to-interference-plus-noise~ratio}
\newacronym{BS}{BS}{base~station}
\newacronym{Eav}{Eav}{eavesdropper}
\newacronym{mmWave}{mmWave}{millimeter~wave}
\newacronym{AN}{AN}{artificial~noise}
\newacronym{CSI}{CSI}{channel~state~information}
\newacronym{WPT}{WPT}{wireless~power~transfer}
\newacronym{WPC}{WPC}{wireless~power~communication}
\newacronym{SWIPT}{SWIPT}{simultaneous~wireless~information~and~power~transfer}
\newacronym{MEC}{MEC}{mobile~edge~computing}
\newacronym{SC}{SC}{secrecy~capacity}
\newacronym{SR}{SR}{secrecy~rate}
\newacronym{UAV}{UAV}{unmanned~aerial~vehicle}
\newacronym{DoF}{DoF}{degree~of~freedom}
\newacronym{BER}{BER}{bit~error~ratio}
\newacronym{NOMA}{NOMA}{non-orthogonal~multiple~access}
\newacronym{LoS}{LoS}{line-of-sight}
\newacronym{NLoS}{NLoS}{non-line-of-sight}
\newacronym{THz}{THz}{terahertz}
\newacronym{SNR}{SNR}{signal-to-noise~ratio}
\newacronym{SDR}{SDR}{semidefinite~relaxation}
\newacronym{CCP}{CCP}{convex-concave~procedure}
\newacronym{IoE}{IoE}{internet-of-everything}
\newacronym{AR}{AR}{augmented~reality}
\newacronym{MR}{MR}{mixed~reality}
\newacronym{VR}{VR}{virtual~reality}
\newacronym{VLC}{VLC}{visible~light~communications}
\newacronym{MM}{MM}{majorization-minimization}
\newacronym{QCQP}{QCQP}{quadratically~constrained~quadratic~programming}
\newacronym{IoT}{IoT}{internet~of~things}
\newacronym{V2X}{V2X}{vehicle-to-everything}
\newacronym{V2V}{V2V}{vehicle-to-vehicle}
\newacronym{ASR}{ASR}{average~secrecy~rate}
\newacronym{ASC}{ASC}{average~secrecy~capacity}
\newacronym{SSR}{SSR}{sum~secrecy~rate}
\newacronym{SER}{SER}{symbol~error~rate}
\newacronym{ESC}{ESC}{ergodic~secrecy~capacity}
\newacronym{D2D}{D2D}{Device-to-Device}
\newacronym{RRS}{RRS}{reconfigurable~refractive~surface}
\newacronym{IOS}{IOS}{intelligent~omni-surface}
\newacronym{SOCP}{SOCP}{second~order~cone~programming}
\newacronym{SIC}{SIC}{successive~interference~cancellation}
\newacronym{2D}{2D}{two-dimensional}
\newacronym{DC}{DC}{direct-current}
\newacronym{WBAN}{WBAN}{wireless~body~area~network}
\newacronym{TDD}{TDD}{time~division~duplexing}
\newacronym{CRN}{CRN}{cognitive~radio~network}
\newacronym{AP}{AP}{access~point}
\newacronym{ISAC}{ISAC}{integrated~sensing~and~communications}
\newacronym{JSAC}{JSAC}{joint~sensing~and~communications}
\newacronym{MSE}{MSE}{mean~square~error}
\newacronym{IM/DD}{IM/DD}{intensity~modulation~and~direct~detection}
\newacronym{BF}{BF}{beamforming}
\newacronym{LED}{LED}{light~emitting~diode}
\newacronym{SPSC}{SPSC}{strictly~positive~secrecy~capacity}
\newacronym{FSO}{FSO}{free~space~optical}
\newacronym{RGB}{RGB}{red-green-blue}
\newacronym{AI}{AI}{artificial~intelligence}
\newacronym{WPAN}{WPAN}{wireless~personal~area~network}
\newacronym{WSSCE}{WSSCE}{weighted~sum~secrecy~computation~efficiency}
\newacronym{AANET}{AANET}{aeronautical~Ad-hoc~networks}
\newacronym{DNN}{DNN}{deep~neural~network}
\newacronym{SDP}{SDP}{semidefinite~programming}
\newacronym{LC}{LC}{liquid~crystal}
\newacronym{COP}{COP}{connection~outage~probability}
\newacronym{ANT}{ANT}{average~number~of~transmission}
\newacronym{EST}{EST}{effective~secrecy~throughput}
\newacronym{IP}{IP}{intercept~probability}
\newacronym{PPSC}{PPSC}{probability~of~positive~secrecy~capacity}
\newacronym{HARQ}{HARQ}{hybrid~automatic~repeat~request}
\newacronym{IRIS}{RIS}{illegal~reconfigurable~intelligent~surface}
\newacronym{WSNs}{WSNs}{wireless~sensor~networks}
\newacronym{IoMT}{IoMT}{internet~of~medical~things}
\newacronym{CoMP}{CoMP}{coordinate~multi-point}
\newacronym{3D}{3D}{three-dimensional}
\newacronym{PN}{PN}{primary~network}
\newacronym{SN}{SN}{secondary~network}
\newacronym{BackCom}{BackCom}{backscatter~communication}
\newacronym{EH}{EH}{energy~harvesting}
\newacronym{STAR-RIS}{STAR-RIS}{simultaneous~transmitting~and~reflecting~reconfigurable~intelligent~surface}
\newacronym{SymR}{SymR}{symbiotic~radio}
\newacronym{MA}{MA}{movable~antenna}
\newacronym{FPA}{FPA}{fixed~position~antenna}
\newacronym{RSMA}{RSMA}{rate~splitting~multiple~access}
\newacronym{MWN}{MWN}{multiband~wireless~network}
\newacronym{FA}{FA}{fluid~antenna}
\newacronym{FSS}{FSS}{frequency~selective~surface}
\newacronym{B5G}{B5G}{beyond~fifth-generation}
\newacronym{FD}{FD}{full-duplex}
\newacronym{AF}{AF}{amplify-and-forward}
\newacronym{DF}{DF}{decode-and-forward}
\newacronym{BD-RIS}{BD-RIS}{beyond~diagonal~RIS}
\newacronym{BD-IRS}{BD-IRS}{beyond~diagonal~IRS}
\newacronym{IRS}{IRS}{intelligent~reflecting~surface}
\newacronym{SE}{SE}{spectral~efficiency}
\newacronym{mMIMO}{mMIMO}{massive~MIMO}
\newacronym{LS}{LS}{least~squares}
\newacronym{OFDM}{OFDM}{orthogonal~frequency~division~multiplexing}
\newacronym{DFBS}{DFBS}{dual-function~BS}
\newacronym{SCNR}{SCNR}{signal-to-clutter-plus-noise~ratio}
\newacronym{DFRC}{DFRC}{dual-function~radar-communication}
\newacronym{BC}{BC}{broadcast~channels}
\newacronym{SU}{SU}{single-user}
\newacronym{WMMSE}{WMMSE}{weighted~minimum~mean~square~error}
\newacronym{SAA}{SAA}{sample~average~approximation}
\newacronym{CW-DGC}{CW-DGC}{cell-wise~dynamically~group-connected}
\newacronym{TBF}{TBF}{transmission~beamforming}
\newacronym{MRC}{MRC}{maximal~ratio~combining}
\newacronym{SIM}{SIM}{stacked~intelligent~metasurface}
\newacronym{i.i.d.}{i.i.d.}{independent~and~identically~distributed}
\newacronym{IR}{IR}{information~receiver}
\newacronym{ER}{ER}{energy~receiver}
\newacronym{RHS}{RHS}{right-hand~side}
\newacronym{LHS}{LHS}{left-hand~side}
\newacronym{OIRS}{OIRS}{optical~intelligent~reflecting~surface}
\newacronym{OBD-RIS}{OBD-RIS}{optical~BD-RIS}
\newacronym{QC}{QC}{quantum~computing}
\newacronym{SL}{SL}{supervised~learning}
\newacronym{UL}{UL}{unsupervised~learning}
\newacronym{FL}{FL}{federated~learning}
\newacronym{ITU-R}{ITU-R}{international~telecommunication~union~radio~communication}
\newacronym{IMT}{IMT}{international~mobile~telecommunications}
\newacronym{ISG}{ISG}{industry~specification~group}
\newacronym{ETSI}{ETSI}{European~telecommunications~standards~institute}
\newacronym{D-RIS}{D-RIS}{diagonal~RIS}
\newacronym{Tx}{Tx}{transmitter}
\newacronym{Rx}{Rx}{receiver}
\newacronym{ZF}{ZF}{zero-forcing}
\newacronym{TS}{TS}{time-switching}
\newacronym{SEP}{SEP}{symbol~error~probability}
\newacronym{CF-mMIMO}{CF-mMIMO}{cell-free~massive~MIMO}
\newacronym{URLLC}{URLLC}{ultra-reliable~low-latency~communication}
\newacronym{UE}{UE}{user~equipment}
\newacronym{OFDMA}{OFDMA}{orthogonal~frequency~division~multiple~access}
\newacronym{SDMA}{SDMA}{space~division~multiple~access}
\newacronym{CRB}{CRB}{Cram$\acute{\textnormal{e}}$r-Rao~bound}
\newacronym{OMA}{OMA}{orthogonal~multiple~access}
\newacronym{LEO}{LEO}{low~earth~orbit}
\newacronym{FoV}{FoV}{field-of-view}
\newacronym{GEO}{GEO}{geostationary~earth~orbit}
\newacronym{MEO}{MEO}{medium~earth~orbit}
\newacronym{HAP}{HAP}{high~altitude~platform}
\newacronym{NTN}{NTN}{non-terrestrial~network}
\newacronym{ISAT}{ISAT}{integrated~satellite~aerial~and~terrestrial}
\newacronym{WiFi}{WiFi}{wireless~fidelity}
\newacronym{mB-ISAT}{mB-ISAT} {multiband~integrated~satellite~aerial~and~terrestrial}
\newacronym{QoE}{QoE}{quality~of~experience}
\newacronym{S2S}{S2S}{satellite-to-satellite}
\newacronym{S2A}{S2A}{satellite-to-aerial}
\newacronym{A2A}{A2A}{aerial-to-aerial}
\newacronym{A2T}{A2T}{aerial-to-terrestrial}
\newacronym{S2T}{S2T}{satellite-to-terrestrial}
\newacronym{S2A2T}{S2A2T}{satellite-to-aerial-to-terrestrial}
\newacronym{T2T}{T2T}{terrestrial-to-terrestrial}
\newacronym{ELAA}{ELAA}{extremely~large-scale~antenna~array}
\newacronym{QKD}{QKD}{quantum~key~distribution}
\newacronym{eMBB}{eMBB}{enhanced~mobile~broadband}
\newacronym{mMTC}{mMTC}{massive~machine~type~connectivity} 
\glssetcategoryattribute{acronym}{glossdesc}{title}
\glsdisablehyper

\usepackage{enumitem}
\setlist{nosep}

\usepackage{multirow}
\usepackage[export]{adjustbox}
\usepackage{arydshln} 
\usepackage{pifont}
\usepackage{flushend}

\begin{document}

\bstctlcite{IEEEexample:BSTcontrol} 

\title{{Multiband ISAT Networks: Toward Cross-Layer and Environment-Aware Design}}

\author{Stanley~T.~Andeobu, Riley Brownsdon, Sylvester~Aboagye,~\IEEEmembership{Member,~IEEE,} Omar~Maraqa, ~and~Telex~M.~N.~Ngatched,~\IEEEmembership{Senior Member,~IEEE}%

\thanks{
S. T. Andeobu, R. Brownsdon, and S. Aboagye are with the Department of Electrical and Computer Engineering, University of Guelph, Guelph, ON N1G 2W1, Canada (e-mail: \{brownsdr, sandeobu, saboagye\}@uoguelph.ca). O. Maraqa and T. M. N. Ngatched are with the Department of Electrical and Computer Engineering, McMaster University, Hamilton, ON L8S 4L8, Canada (e-mail:\{maraqao, ngatchet\}@mcmaster.ca). 
} 
\thanks{© 2026 IEEE. Personal use of this material is permitted. Permission from IEEE must be obtained for all other uses, in any current or future media, including reprinting/republishing this material for advertising or promotional purposes, creating new collective works, for resale or redistribution to servers or lists, or reuse of any copyrighted component of this work in other works.}}

\markboth{Accepted by IEEE Network, August 2026}%
{Andeobu~\MakeLowercase{\textit{et al.}}: Multiband ISAT Networks: Toward Cross-Layer and Environment-Aware Design}

\maketitle

\begin{abstract}
The evolution of next-generation wireless networks is driven by the need for ultra-high data rates, ultra-reliable low-latency communications, and seamless connectivity across diverse environments, including remote and high-mobility scenarios. To meet these demands, two key paradigm shifts are emerging, namely, the integration of terrestrial and non-terrestrial networks and the transition from single-band operation to multiband wireless networks, leveraging sub-6 GHz, millimeter-wave, terahertz (THz), visible light, and free-space optical technologies. This convergence gives rise to multiband integrated satellite aerial and terrestrial (mB-ISAT) networks that offer a promising approach to expand network capacity, support various industries, and increase digital inclusion in 6G and beyond networks. This article, for the first time, provides a forward-looking perspective on mB-ISAT networks and reveals that efficient operation requires cross-layer and environment-aware design, where band selection and resource allocation are jointly optimized across satellite, aerial, and terrestrial layers based on link distance, atmospheric conditions, and network dynamics. We highlight key architectural features, use cases, and fundamental design challenges, and illustrate core design insights through a case study on multiband backhaul in an ISAT network, demonstrating how coordinated multiband transmission and multi-layer architectures can significantly enhance reliability and achievable data rates. This article provides new insights and outlines key research directions toward realizing robust, scalable, and high-capacity connectivity in future wireless systems.
\end{abstract}


\maketitle

\section{Introduction}
\IEEEPARstart{T}{he} next generation of wireless networks must support emerging usage scenarios such as \gls{eMBB}, \gls{URLLC}, \gls{mMTC}, networked sensing, and network artificial intelligence, requiring higher data rates, lower latency, and larger capacity. Additionally, ensuring seamless user experience in high mobility environments, on planes and ships, and in remote, rural, and indigenous communities is crucial to supporting universal high-quality connections and bridging the digital divide.

To enable such applications, next-generation wireless networks will witness two primary paradigm shifts: (i) from mainly terrestrial networks to an integrated terrestrial and \glspl{NTN}, where satellite, aerial, and terrestrial \glspl{AP} coexist~\cite{9992172}; (ii) from sub-6 GHz and \gls{mmWave} operating frequency bands to a multiband network where sub-6 GHz, \gls{mmWave}, \gls{THz}, visible light, and \gls{FSO} bands coexist~\cite{9770093,10179155}. The convergence of these trends gives rise to \gls{mB-ISAT} networks, which leverage both multi-layer infrastructure and multi-band operation to enhance coverage, capacity, and reliability. Unlike conventional single-band \gls{ISAT} systems and heterogeneous networks that integrate diverse  terrestrial \glspl{AP}, \gls{mB-ISAT} networks exploit complementary spectrum bands and network layers to improve adaptability, robustness, and capacity, as summarized in Fig.~\ref{MB_ISAT}. By exploiting additional network layers and aggregated spectrum, \gls{mB-ISAT} networks enable flexible spectrum allocation and \gls{QoS} optimization.

At present, multiband communication has mostly been investigated for terrestrial networks~\cite{10179155,10438479} and \gls{THz} transmission in \gls{ISAT} networks has received little attention. The unique characteristics of \gls{ISAT} networks -- including multi-layer topology, heterogeneous mobility across space, air, and ground layers, extreme propagation variability, and long-distance links -- introduce fundamental challenges that are absent in terrestrial multiband systems. These differences necessitate new cross-layer and environment-aware design approaches that go beyond conventional multiband strategies to fully exploit the potential of \gls{ISAT} networks. This article provides the first comprehensive and forward-looking perspective on \gls{mB-ISAT} networks.  The main contributions are summarized as follows.

\begin{itemize}
    \item We present the first unified and forward-looking overview of \gls{mB-ISAT} networks, highlighting their architecture, emerging use cases and design challenges. This demonstrates the necessity and significance of integrating multiband wireless and \gls{ISAT} networks.
    \item We propose a cross-layer and environment-aware framework that jointly adapts band selection and resource allocation across satellite, aerial, and terrestrial layers. 
    \item We propose two- and single-layer multiband wireless backhaul for \gls{ISAT} networks and provide a case study that demonstrates the benefits of coordinated multiband transmission and multi-layer relaying under diverse propagation conditions.
    \item We identify future research directions for practical \gls{mB-ISAT} networks. 
\end{itemize}

\section{Related Works}
\subsection{Multiband Wireless Networks}
Current \gls{5G} networks exploit  licensed sub-6 GHz and \gls{mmWave} frequency spectra, which are increasingly congested and limit support for emerging services and applications. Exploring new and unoccupied spectra, such as \gls{THz}, visible light, and \gls{FSO} bands, and their coexistence with sub-6 GHz and \gls{mmWave} bands is crucial for next-generation networks, where different bands provide complementary coverage, capacity, and reliability characteristics. Despite their potential, multiband wireless networks remain relatively underexplored. In~\cite{9770093}, the authors summarized the resource management challenges in \gls{6G} networks and proposed a joint network selection and subchannel allocation problem for \gls{RF}/\gls{THz} multiband network. Their results showed that multiband networks always guarantee high QoS for all users, while single-band networks do not. In~\cite{10179155}, the authors introduced fundamental challenges and architectures of stand-alone and integrated multiband networks, proposed a molecular absorption-aware user offloading metric, and performed a quantitative performance assessment for the RF/THz multiband network. Their analysis showed that standalone multiband networks provide higher spectral efficiency, while integrated multiband networks offer better deployment cost efficiency with fewer BSs. The study in~\cite{10438479} provided a comprehensive tutorial on the transition to multiband networks in \gls{6G} and beyond, detailed challenges in various technical aspects, and examined resource allocation optimization problems, solution methods, and performance metrics. Their results showed that, under high molecular absorption loss, the THz/RF multiband network performed similarly to this RF network. Thus, it is essential to develop adaptive techniques in selecting transmission bands.
 
\vspace*{-3mm}
\subsection{ISAT Networks}
Achieving global connectivity and digital inclusion requires network architectures that can extend coverage beyond the reach of terrestrial infrastructure, which alone cannot reliably serve remote and rural regions, disaster-affected areas, and temporary high-demand scenarios. Satellite networks can offer wide-area coverage, but their effectiveness is limited by spectrum scarcity, high path loss, energy constraints, operational costs, and latency~\cite{9583851}. Aerial platforms, such as \glspl{UAV} and \glspl{HAP}, complement satellite and terrestrial systems by enabling rapid, low-cost deployment with lower latency and flexible coverage. These advantages have motivated the emergence of \gls{ISAT} networks, which integrate satellite, aerial, and terrestrial layers to deliver ubiquitous, resilient, and cost-effective connectivity with improved quality of experience. Recent studies have explored the architecture, use cases, and enabling technologies of \gls{ISAT} networks.  In~\cite{9992172}, the authors examined typical use cases, network architectures, and standardization activities, demonstrating that dense aerial layers, coordinated spectrum sharing, and advanced interference management are essential for seamless integration of aerial and terrestrial networks. In~\cite{10397567}, the authors discussed key challenges in \gls{ISAT} networks and showed how \gls{AI}/\gls{ML} can facilitate seamless connectivity, resource management, interference mitigation, handover decisions, and spectrum optimization.

\vspace*{-2mm}
\subsection{Backhauling in ISAT Networks}
Backauling in ISAT networks encompasses  \gls{S2S}, \gls{S2A}, \gls{A2A}, \gls{A2T}, \gls{S2T}, \gls{T2T}, and \gls{S2A2T} wireless links. Designing reliable backhaul is challenging because atmospheric conditions, long transmission distances, and the mobility of aerial and satellite \glspl{AP} significantly affect link quality. Most studies have focused on \gls{A2A} backhaul (e.g., \gls{HAP}-\gls{UAV} \gls{FSO}-based~\cite{10645309} and sub-\gls{THz}-based networks), \gls{S2T} \gls{mmWave}-based backhaul~\cite{10901965}, and \gls{A2T} \gls{FSO}-based backhaul~\cite{10539344}. The authors in~\cite{10645309} investigated a backhauling architecture in which a \gls{HAP} provides an \gls{FSO}-based backhaul to multiple \gls{UAV}-mounted \glspl{BS} under imperfect channel state information and atmospheric turbulence.  In~\cite{10901965}, the authors explored \gls{S2T} backhauling with carrier aggregation and jointly optimized load balancing and backhaul resource allocation under dynamic channel and \gls{QoS} constraints using a diffusion-based multi-agent deep reinforcement learning framework. The proposed approach achieved higher throughput with fewer activated carriers and improved \gls{EE} compared to conventional learning-based methods. In~\cite{10539344}, the authors presented a step-by-step design methodology for single- and multiple-layer airborne \gls{FSO} backhaul network where \glspl{HAP} and \glspl{UAV} support terrestrial \glspl{BS} under \gls{LoS} constraints. The results showed that multi-layer airborne relaying significantly improves backhaul robustness and coverage compared to single-hop aerial links. Despite these advances, \gls{THz}-based backhauling remains largely unexplored in satellite and aerial networks, and existing works do not address cross-band adaptability. In~\cite{10341311}, the authors presented the only study to date on multiband \gls{THz}/\gls{mmWave} \gls{S2A2T} backhauling and showed that multiband \gls{THz}/\gls{mmWave} backhauling outperforms single-band RF-only and \gls{THz}-only solutions in terms of coverage probability, achievable data rate, and node fairness.

\begin{figure*}[!t]
\centering
\vspace{-1em}
\includegraphics[width=0.75\textwidth]{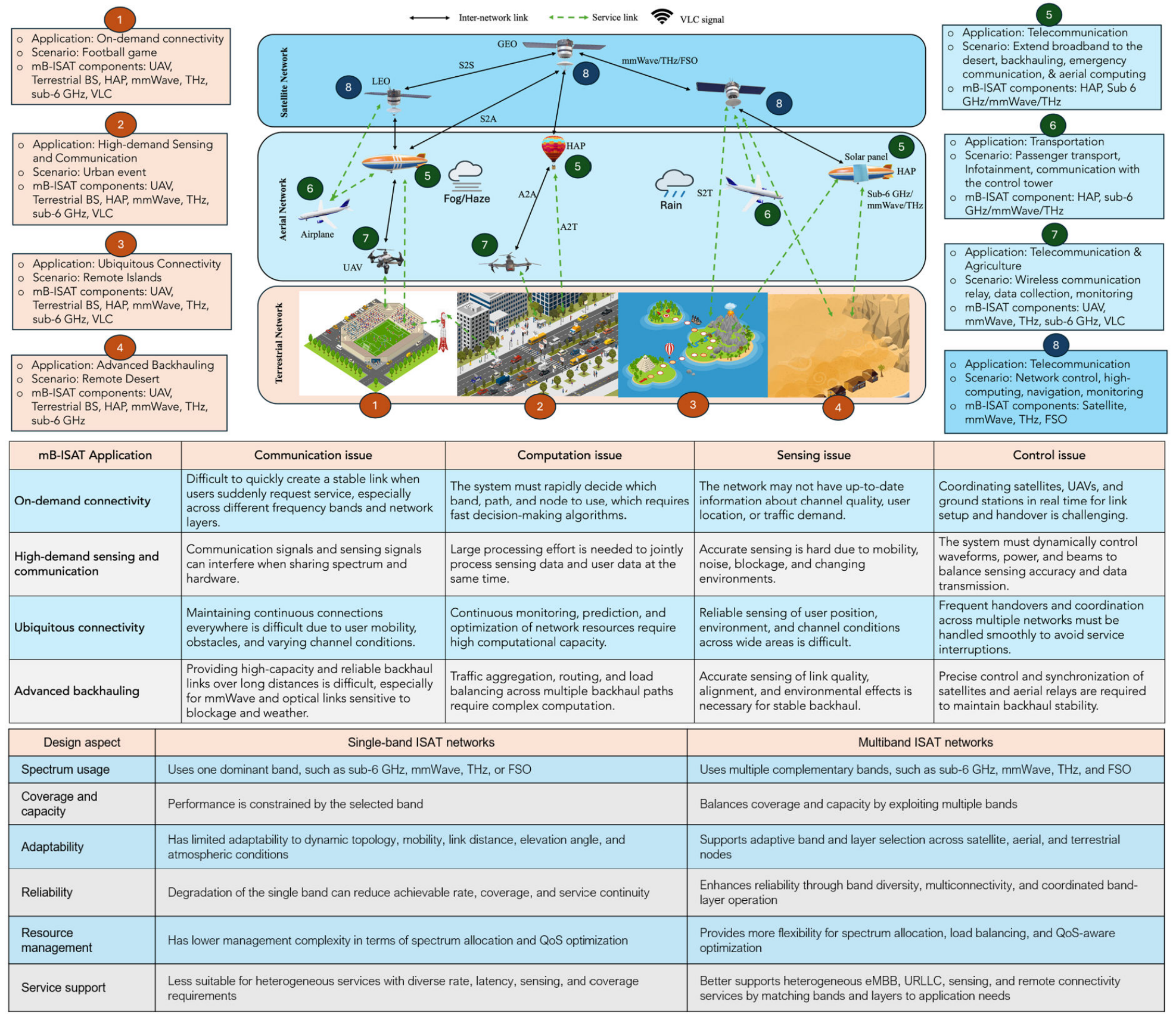}
\caption{Conceptual overview of \gls{mB-ISAT} networks and the motivation for cross-layer and environment-aware design. This figure illustrates representative application scenarios, heterogeneous multiband links across satellite, aerial, and terrestrial layers, the associated communication, computation, sensing, and control challenges, and the key design advantages of mB-ISAT networks over single-band counterparts.}
\label{MB_ISAT}
\vspace{-1em}
\end{figure*}

\vspace*{-2mm}
\subsection{Multiconnectivity and Multiband Aggregation}
Multiconnectivity and multiband aggregation enable enhanced mobility, reliability, and flexibility in \gls{mB-ISAT} networks. The continuous mobility of satellites, aerial \glspl{AP}, and users leads to highly dynamic topologies, requiring advanced handover mechanisms across network tiers and frequency bands. Soft handover schemes that combine multiconnectivity with multiband aggregation can significantly improve mobility support. Moreover, multiband-enabled multiconnectivity facilitates reliable and efficient computation offloading by allowing users and \gls{IoT} devices to distribute tasks across multiple satellite, aerial, and terrestrial \glspl{AP}. Exploiting frequency bands with complementary coverage and capacity characteristics further enables load balancing, low latency, and high reliability for \gls{URLLC} applications. Despite these benefits, multiconnectivity and multiband aggregation remain largely underexplored in multiband wireless networks, particularly in \gls{mB-ISAT} systems.

\vspace*{-2mm}
\subsection{Research Gaps and Lessons Learned}
The overview of \gls{mB-ISAT} highlights that multiband wireless networking is a key enabler of ubiquitous, high-capacity, and resilient connectivity in \gls{ISAT} networks. Existing studies highlight the importance of intelligent resource management, learning-assisted deployment, and coordinated spectrum sharing in multiband systems. However, most current research focuses on terrestrial multiband or single-band designs and considers only limited \gls{ISAT} link types, which do not capture the strong dependence of band performance on link distance, atmospheric conditions, and node mobility in \gls{ISAT} systems. Consequently, cross-band adaptation and multiconnectivity-aware optimization remain largely unexplored in \gls{mB-ISAT} networks. These gaps motivate  holistic \gls{mB-ISAT} frameworks that jointly optimize multiband transmission, multiconnectivity, and dynamic network topology through coordinated, cross-layer, and environment-aware designs.

\vspace*{-2mm}
\section{Multiband ISAT: Use Cases}
This section discusses the key use cases of the envisioned \gls{mB-ISAT} architecture depicted in Fig.~\ref{MB_ISAT}.

\vspace*{-4mm}
\subsection{Ubiquitous Connectivity}
Achieving ubiquitous connectivity with high reliability, capacity, and adaptability requires the integration of multiband transmission and \gls{ISAT} networks. While multi-layer infrastructure provides broad coverage, multiband operation enables dynamic adaptation to heterogeneous propagation conditions, link distances, and service requirements. This is particularly important in \gls{ISAT} networks, where links such as \gls{S2S}, \gls{S2A}, \gls{A2A}, and \gls{A2T} experience diverse channel characteristics and environmental conditions. For example, in remote rural areas, an \gls{LEO} satellite can provide wide-area coverage using a robust lower-frequency link, while a \gls{HAP} or \gls{UAV} relay can exploit \gls{mmWave}, \gls{THz}, or \gls{FSO} links for high-capacity backhaul depending on weather and \gls{LoS} conditions. Therefore, \gls{mB-ISAT} networks are required to achieve not only ubiquitous coverage but also reliable, high-capacity, and adaptive connectivity through cross-layer and environment-aware resource management.

\vspace*{-4mm}
\subsection{On-Demand Connectivity}
\gls{mB-ISAT} networks enable on-demand connectivity by dynamically leveraging satellite, aerial, and terrestrial resources to support time-varying and mission-critical scenarios such as emergencies, large-scale events, and disaster-affected regions. In such environments, network topology and traffic demand change rapidly, requiring adaptive deployment of \glspl{HAP} and \glspl{UAV} and flexible integration with satellite links for coverage and backhaul connectivity. For example, after natural disasters or during large events, \glspl{UAV} and \glspl{HAP} can provide temporary access and backhaul while satellites offer wide-area connectivity. Unlike fixed terrestrial infrastructure, \gls{mB-ISAT} networks can dynamically adapt band and layer selection based on congestion, blockage, atmospheric conditions, and service requirements to provide reliable and energy-efficient connectivity.

\vspace*{-4mm}
\subsection{High-demand Sensing and Communication Applications}
\gls{6G} and beyond networks are expected to support ultra-high data rates, ultra-low latency, high-resolution sensing, and energy-efficient operation for emerging applications such as autonomous systems, extended reality, and holographic communications. \gls{mB-ISAT} networks address these requirements by dynamically selecting  frequency bands and \glspl{AP} based on application demands and channel conditions. For instance, in a smart transport corridor, autonomous vehicles, roadside sensors, and drones may exchange real-time video, sensing data, and control information. Terrestrial \glspl{AP} can provide low-latency local connectivity, while \glspl{UAV}, \glspl{HAP}, and satellite links extend coverage beyond dense terrestrial infrastructure. High-capacity links using \gls{mmWave}, \gls{THz}, and \gls{FSO} can support data-intensive sensing and video transmission under favorable \gls{LoS} conditions, while lower-frequency bands maintain reliable control links during blockage, mobility, or adverse weather. Therefore, \gls{mB-ISAT} networks enable reliable joint communication and sensing across heterogeneous environments.

\vspace*{-3mm}
\subsection{Advanced Backhauling}
\gls{mB-ISAT} networks leverage multi-layer satellite, aerial, and terrestrial architectures to provide flexible, resilient, and scalable backhaul connectivity. This capability is particularly valuable in remote or hard-to-reach environments, where deploying conventional backhaul infrastructure such as optical fiber can be costly and time-consuming. For example, in a remote mining site or island community, terrestrial \glspl{AP} can provide local access, while a \gls{HAP}, \gls{UAV}, or \gls{LEO} satellite establishes wireless backhaul connectivity to the core network. High-capacity \gls{mmWave}, \gls{THz}, and \gls{FSO} links can be selected under favorable propagation conditions, whereas more reliable bands or alternative relay paths can maintain connectivity under blockage, long distances, or adverse weather. Therefore, backhaul performance depends on link distance, atmospheric conditions, and cross-layer coordination. By exploiting multiband transmission and multiconnectivity, \gls{mB-ISAT} networks provide adaptive backhaul operation with high data rates and improved resilience across diverse deployment scenarios.

\vspace*{-3mm}

\subsection{IoT-enabled Applications}
\gls{mB-ISAT} networks  support large-scale \gls{IoT}-enabled applications in remote, rural, agricultural, industrial, and emergency environments where terrestrial connectivity is limited.  In these scenarios, ground sensors collect environmental, agricultural, or industrial data, while \glspl{UAV}, \glspl{HAP}, and satellites provide coverage extension, relay, and backhaul connectivity. Multiband operation enables adaptation to diverse \gls{IoT} requirements in terms of data rate, latency, energy consumption, and reliability. Lower-frequency bands can support reliable wide-area access for low-rate sensing, whereas \gls{mmWave}, \gls{THz}, and \gls{FSO} links enable high-capacity data aggregation and backhaul under favorable propagation conditions. For example, precision agriculture can leverage sensors, \glspl{UAV}, and satellite links for data collection and connectivity. When high-frequency links are degraded by weather, blockage, or distance, traffic can be redirected to more reliable bands or relay paths, enabling resilient \gls{IoT} services across diverse environments.

\vspace*{-2mm}
\subsection{Transportation Applications}
Intelligent transportation systems involving aircraft, ships, trains, and connected vehicles require continuous connectivity, reliable control signaling, and sensing support. Unlike fixed terrestrial users, transportation platforms experience high mobility, frequent handovers, rapidly changing link distances, and time-varying propagation conditions. Multi-layer \gls{ISAT} networks can maintain service continuity across routes beyond terrestrial coverage, while multiband operation enables adaptive handover and band selection based on mobility, link conditions, and service requirements. For example, an aircraft operating over oceans or remote regions can rely on satellite links for wide-area connectivity and control communication, while \gls{HAP} or \gls{UAV} relays can provide additional coverage near airports or high-density air corridors. Reliable lower-frequency bands can maintain safety-critical signaling during mobility and adverse conditions, whereas \gls{mmWave}, \gls{THz}, and \gls{FSO} links can support high-capacity passenger services and operational data transfer under favorable \gls{LoS} and weather conditions.

\vspace*{-2mm}
\section{Multiband ISAT: Proposed Framework and Design Considerations}

\subsection{Cross-Layer and Environment-Aware Framework}
\begin{figure*}[!t]
\centering
\vspace{-1em}
\includegraphics[width=0.9\textwidth]{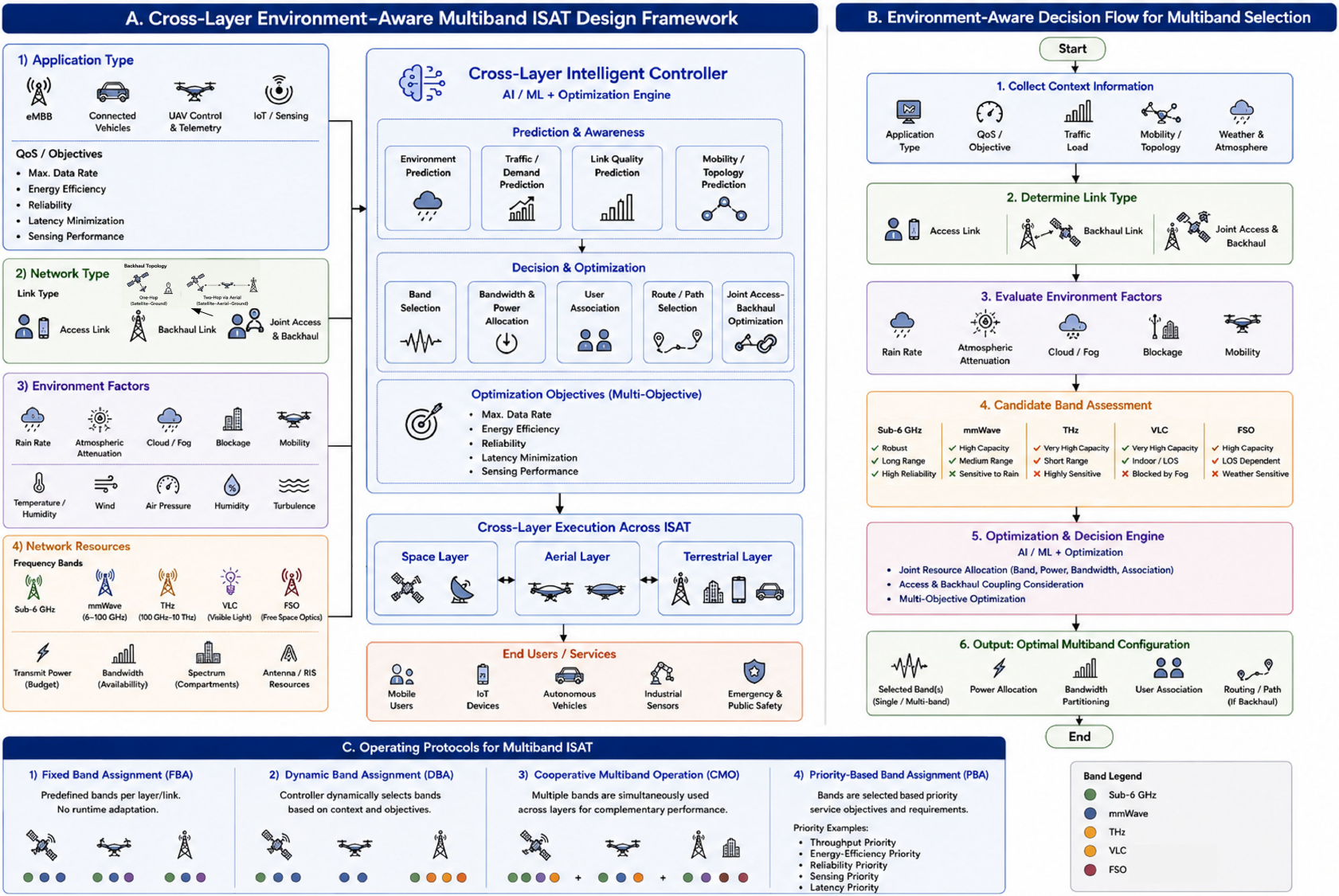}

\caption{Proposed cross-layer and environment-aware framework for \gls{mB-ISAT} networks.}
\label{des_frame}
\vspace{-1em}
\end{figure*}

Fig.~\ref{des_frame} presents the proposed unified framework for cross-layer and environment-aware operation in \gls{mB-ISAT} networks. Here, environment-aware design refers to the network's ability to continuously sense environmental and network conditions and integrate this contextual information into resource-management decisions, enabling adaptive multiband operation. The framework integrates an intelligent cross-layer controller, context-aware decision engine, and adaptive operating protocols to jointly optimize multiband communication across the satellite, aerial, and terrestrial layers.

Fig.~2~(A) depicts the cross-layer intelligent controller at the core of the framework. 
The controller exploits four classes of inputs: application type, network type, environmental factor, and available network resources. These inputs are processed together with prediction modules for traffic demand, user mobility, and link quality evolution, enabling proactive, system-wide optimization rather than reactive adaptation to instantaneous conditions. As a result, resource allocation and band selection can be jointly optimized across satellites, \glspl{HAP}/\glspl{UAV}, and terrestrial BSs, avoiding the limitations of isolated per-layer decision-making.

Fig.~2~(B) illustrates the environment-aware decision process. An optimization module evaluates contextual information gathered from the network and surrounding environment to determine the most suitable configuration for the current application type and environmental state. Unlike static operation, this process evolves continuously with changes in traffic load, mobility patterns, atmospheric conditions, and link quality, enabling adaptive and context-aware operation across heterogeneous mB-ISAT deployments.

Fig.~2~(C) summarizes the operating protocols that translate controller outputs into actionable network behavior. Four modes are considered: fixed band assignment, dynamic band assignment, cooperative multiband operation, and priority-based assignment. Each mode embodies a different balance between complexity, adaptability, and performance, providing practical mechanisms for enforcing controller decisions across the space-air-terrestrial layers.

\vspace{-2mm}
\subsection{Design Considerations}
The heterogeneous architecture of \gls{mB-ISAT} networks introduces several design challenges beyond conventional terrestrial systems as discussed below.

\subsubsection{Cross-Layer Resource Allocation}
The efficient operation of \gls{mB-ISAT} networks requires resource allocation across satellite, aerial, and terrestrial layers and multiple frequency bands, including band selection, bandwidth partitioning, power allocation, and user association. Unlike conventional terrestrial systems, mB-ISAT networks exhibit strong coupling between access and backhaul links, heterogeneous propagation conditions, and dynamic network topology, resulting in high-dimensional  optimization problems with mixed discrete and continuous variables. Existing studies have demonstrated the benefits of joint optimization in \gls{ISAT} systems through backhaul-aware scheduling~\cite{10993317}, joint user association and power allocation~\cite{9583851}, and holistic resource orchestration involving user association, bandwidth allocation, cache placement, and \gls{HAP} location selection~\cite{11195993}. However, these studies mainly focus on single-band systems and do not fully exploit multiband transmission or multiconnectivity.  Therefore, resource allocation in \gls{mB-ISAT} networks must evolve toward coordinated, cross-layer, and multiband-aware strategies that jointly consider access and backhaul interactions while adapting to propagation variability and service requirements. Emerging \gls{AI}/\gls{ML} techniques -- such as deep reinforcement learning for real-time control, federated learning for distributed coordination, and  graph neural networks for modeling dynamic multilayer topologies -- provide promising tools for scalable and adaptive resource management in complex \gls{mB-ISAT} environments.

\subsubsection{Multi-Layer Access Point Deployment Strategies}
\gls{mB-ISAT} networks integrate mobile non-terrestrial nodes (i.e., \gls{GEO}/\gls{MEO}/\gls{LEO} satellites, \glspl{HAP}, and \glspl{UAV}) with fixed terrestrial infrastructure operating across heterogeneous frequency bands. These \glspl{AP} differ significantly in altitude, transmit power, bandwidth, and propagation characteristics, making joint deployment optimization a fundamental challenge. Effective \gls{mB-ISAT} operation requires determining the number, type, and three-dimensional  placement of non-terrestrial \glspl{AP} to balance coverage, throughput, and cost under \gls{QoS}, backhaul, and geographical constraints. Recent works have demonstrated that joint optimization of aerial platform placement and user association can significantly improve system performance compared to conventional approaches~\cite{10944425}. However, existing studies largely focus on single-band systems and do not capture the impact of multiband propagation, altitude-dependent channel characteristics, and the interplay between stand-alone and integrated multiband architectures~\cite{10179155}. As a result, deployment strategies for \gls{mB-ISAT} networks that jointly account for these factors remain largely unexplored.

\subsubsection{User and Access Point Mobility Management}
\gls{mB-ISAT} networks are characterized by the simultaneous mobility of users and non-terrestrial \glspl{AP}, operating alongside fixed terrestrial infrastructure. The heterogeneous mobility patterns across space, air, and ground layers -- combined with multiband operation and spectrum sharing -- make mobility management fundamentally more complex than in terrestrial networks. Coverage characteristics vary significantly across layers, with aerial \glspl{AP} providing localized and flexible coverage, while satellite coverage depends on elevation angle and predominantly relies on \gls{LoS} links. The mobility of non-terrestrial \glspl{AP}, together with user movement, results in frequent horizontal and vertical handovers across network layers and frequency bands, potentially leading to group handovers, signaling congestion, and \gls{QoS} degradation. As a result, effective mobility management must be both service-aware and architecture-aware, accounting for diverse latency and reliability requirements (e.g., \gls{eMBB}, \gls{URLLC}, and \gls{mMTC}). Intelligent, context-aware mobility management -- enabled by softwarized network architectures such as software-defined networking, network function virtualization, and network slicing, together with predictive analytics -- can proactively anticipate handovers, centrally coordinate multi-layer resource allocation, and dynamically migrate mobility-related network functions or reconfigure service slices. These capabilities enable efficient trajectory optimization of non-terrestrial \glspl{AP}, reduce signaling overhead, mitigate coverage gaps, and ensure seamless service continuity in \gls{mB-ISAT} networks.

\subsubsection{Synchronization}
Synchronization is a critical challenge in \gls{mB-ISAT} networks due to long and time-varying propagation delays, high Doppler shifts, and the mobility of non-terrestrial \glspl{AP}. Unlike terrestrial systems, where timing offsets are typically smaller and vary more slowly, synchronization in \gls{mB-ISAT} networks must account for large and dynamic delays across satellite, aerial, and terrestrial links, as well as frequency offsets induced by high relative velocities. These effects can lead to significant timing misalignment and carrier frequency offsets, degrading the performance of multiband transmission, multiconnectivity, and handover procedures. To address this, 3GPP Release~17 introduces a dual-loop uplink synchronization framework for \glspl{NTN} that combines open-loop delay pre-compensation with closed-loop timing advance updates, while mitigating double-correction effects through slew-rate-limited timing advance control~\cite{10192287}. Recent studies further enhance synchronization accuracy by modeling time drift using Kalman-filter-based estimation and enabling global navigation satellite system-free Doppler estimation for uplink synchronization in satellite-terrestrial integrated networks~\cite{10849713}. Overall, robust synchronization mechanisms that can operate across multiple layers and frequency bands are essential to ensure reliable communication and seamless operation in \gls{mB-ISAT} networks.

\subsubsection{Standardization}
Existing standardization efforts have mainly focused on single-band communications and  the separate development of terrestrial and \glspl{NTN}. In the \glspl{NTN} context, 3GPP initiated study items in Releases 15-16 on satellite integration, covering use cases, channel models, and high-level requirements. Release 17 provided the first normative specifications, supporting \gls{5G} New Radio over \gls{LEO}, \gls{MEO}, \gls{GEO} satellites and \gls{HAP}/\gls{UAV} platforms with specific bands (e.g., L- and S-bands), while Releases 18-19 enhanced mobility management, coverage, regenerative payloads, and device support. These activities advance \gls{NTN} within \gls{5G}/\gls{5G}-Advanced and \gls{IMT}-2030 frameworks. However, these efforts do not address the unique requirements of \gls{mB-ISAT} networks, where multi-layer architectures and multiband operation must be jointly considered. In particular, the lack of unified standards for cross-layer interoperability, multiband spectrum utilization, and heterogeneous network coordination poses significant challenges for large-scale deployment. To enable practical realization of \gls{mB-ISAT} systems, future standardization efforts must define common frameworks for multiband operation, interoperable interfaces across satellite, aerial, and terrestrial segments, and guidelines for power control, spectrum sharing, and hardware design. Such developments are essential to ensure scalability, regulatory compliance, and widespread commercialization.

\subsection {Lessons Learned}
The design of \gls{mB-ISAT} networks reveals strong interdependencies in deployment, resource allocation, mobility, and synchronization. Sparse or cost-efficient node deployments can increase handovers and signaling overhead, while flexible multiband resource allocation improves spectral efficiency but adds coordination complexity from resource coupling. Latency-critical applications, such as \gls{URLLC}, further constrain satellite and \gls{HAP} trajectory planning as well as terrestrial \gls{AP} placement. These interactions highlight that design decisions cannot be made in isolation, and instead require integrated, cross-layer frameworks that jointly account for multiband transmission, multiconnectivity, and dynamic network topology.

\begin{figure*}[!t]
\centering

\begin{minipage}{0.32\linewidth}
    \centering
    \includegraphics[width=\linewidth]{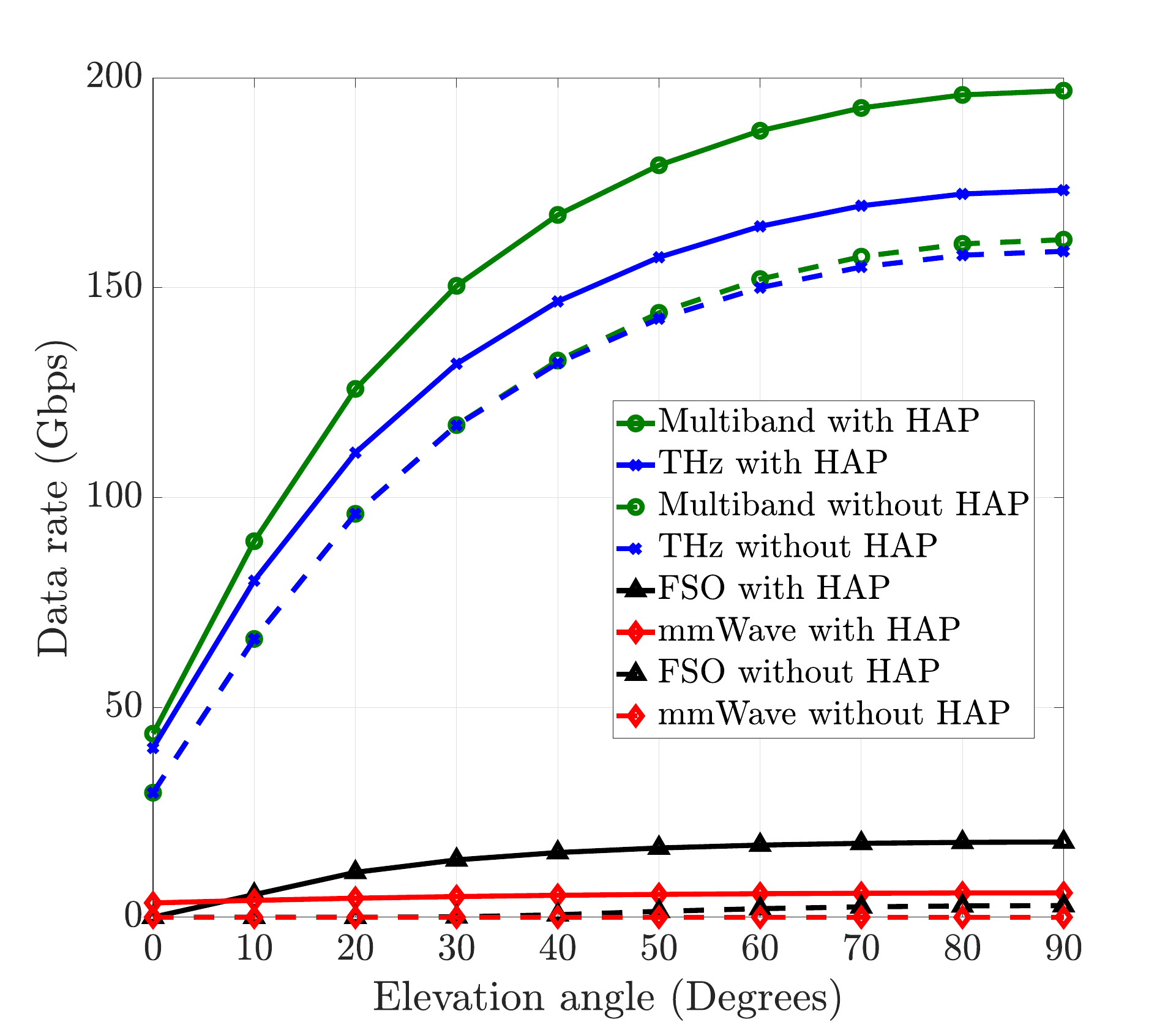}
    \vspace{-3mm}
    \caption{Achievable data rate versus elevation angle.}
    \label{DR_EA}
\end{minipage}
\hfill
\begin{minipage}{0.32\linewidth}
    \centering
    \includegraphics[width=\linewidth]{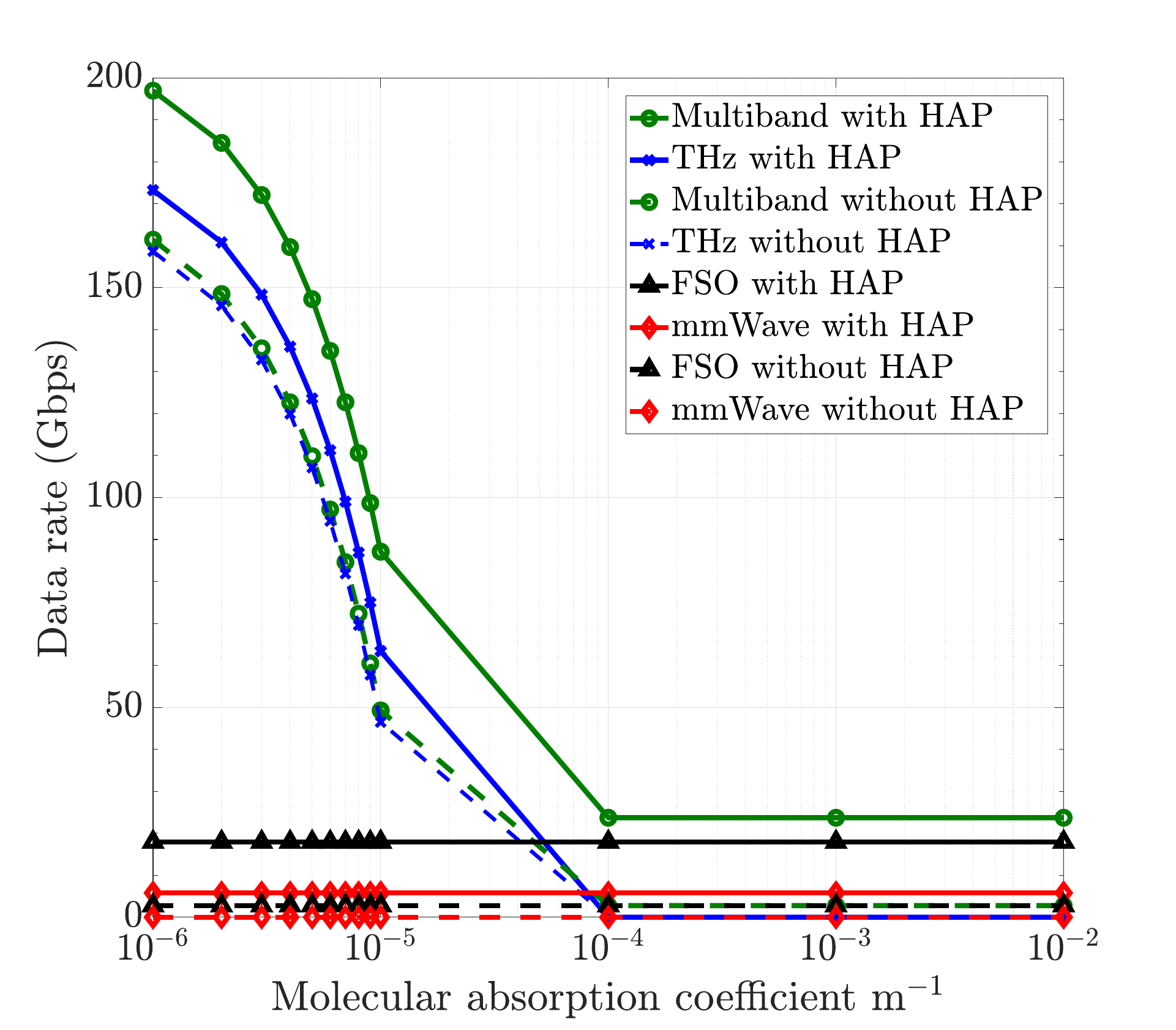}
    \vspace{-3mm}
    \caption{Data rate versus $k(f)$.}
    \label{DR_MOLEC}
\end{minipage}
\hfill
\begin{minipage}{0.32\linewidth}
    \centering
    \includegraphics[width=\linewidth]{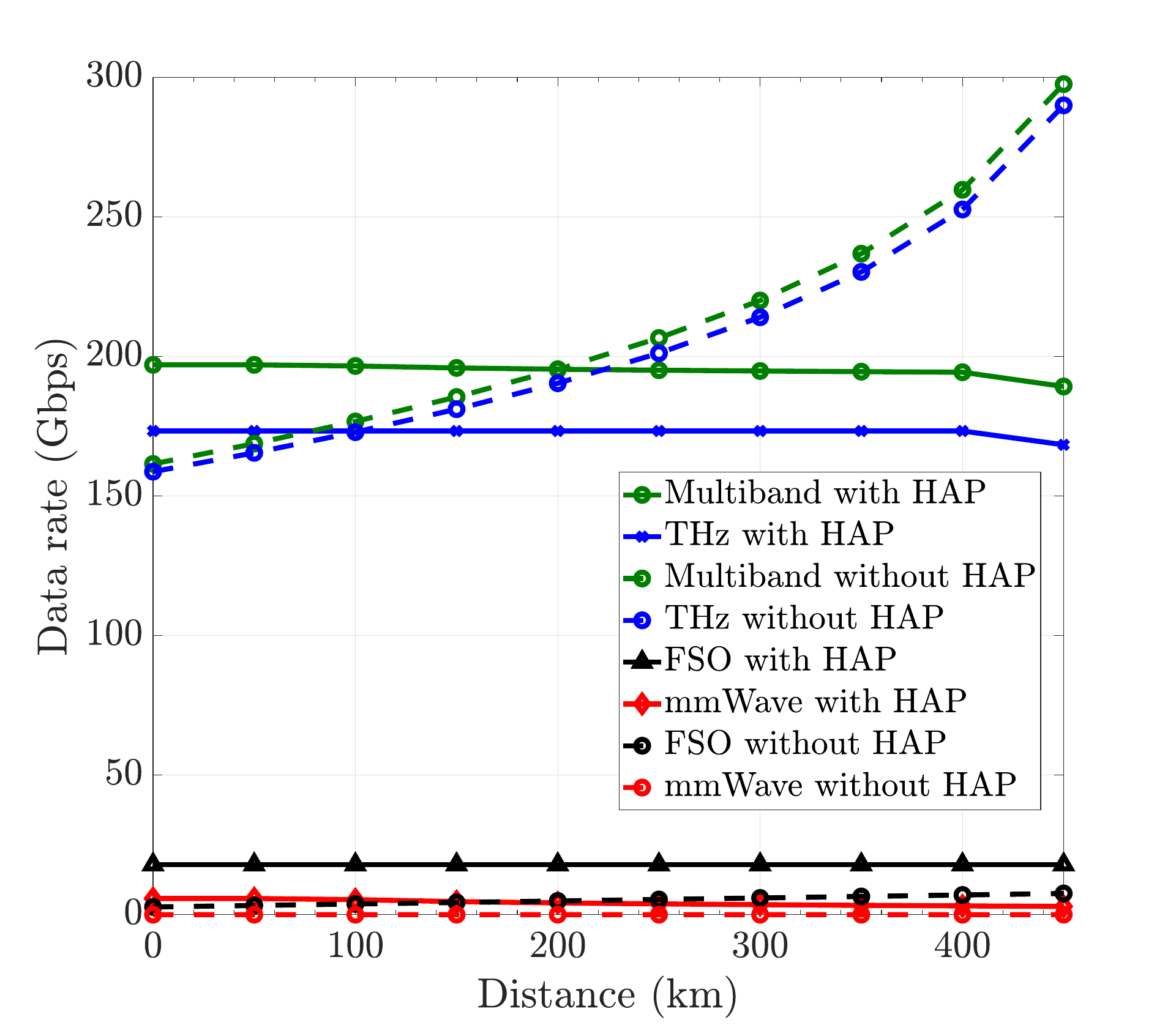}
    \vspace{-3mm}
    \caption{Data rate versus distance.}
    \label{resm3}
\end{minipage}
\vspace{-2mm}
\end{figure*}

\vspace*{-2mm}
\section{Case Study: Multiband Backhaul in ISAT} 
\subsection{System Overview and Goal Description} This case study investigates how multiband transmission and multi-layer architectures can be exploited to design reliable and high-capacity backhaul links in \gls{ISAT} networks. In particular, we aim to answer the fundamental design question of how cross-band propagation effects, link distance, and the placement of non-terrestrial \glspl{AP} jointly impact the performance of \gls{mB-ISAT} backhauling. To that end, we introduce two backhaul architectures: (i) a two-layer multiband backhaul comprising a satellite, a \gls{HAP}, and a terrestrial \gls{AP}, enabling \gls{S2A} and \gls{A2T} transmissions, and (ii) a single-layer multiband backhaul relying on direct \gls{S2T} transmission, as illustrated in Fig.~\ref{MB_ISAT}.  Although practical systems employ \gls{LEO} constellations, we consider a single LEO satellite to isolate the effects of multiband propagation and relaying. The design insights gained from this analysis remain applicable to constellation-based deployments. The \gls{HAP} is deployed directly above the terrestrial \gls{AP} at an altitude of $20$ km, while the \gls{LEO} satellite is placed on a spherical surface at $500$ km above the Earth. Each \gls{AP} is equipped with \gls{FSO}/\gls{THz}/\gls{mmWave} multiband transceivers. The \gls{THz} transceiver operates at $140$ GHz with a bandwidth of $18$ GHz, transmit power of $30$ dBW, noise power of $1\times 10^{-13}$ W, and antenna gain of $30$ dB. The \gls{FSO} system uses a wavelength of $1550$ nm, bandwidth of $0.5$ GHz, transmit power of $40$ dBm, noise power of $1\times 10^{-14}$ W, and antenna gain of $45$ dB. The receiver radius, beamwidth, visibility, large-scale turbulence parameter, and small-scale turbulence parameter are set to $20$ cm, $49$ cm, $50$ km, $4.343$, and $2.492$, respectively. The \gls{mmWave} transceiver operates at $16$ GHz with a bandwidth of $0.5$ GHz, transmit power of $20$ dBW, noise power of $4\times10^{-12}$ W, transmit antenna gain of $30$ dB, and receive antenna gain of $25$ dB. The \gls{S2A} and \gls{A2T} channel models for \gls{THz} and \gls{mmWave} are obtained from~\cite{10341311}, while the \gls{FSO} channel model includes atmospheric turbulence-induced fading and pointing errors, following ~\cite{10645309}. The data rate for the two-layer backhaul is calculated as the minimum  of the satellite-to-\gls{HAP} link and the \gls{FSO} communication. Unless stated otherwise, the molecular absorption coefficient for the \gls{THz} link is set to $10^{-6}$ m$^{-1}$, the rain loss is set to $2$ dB~\cite{10341311}, and the elevation angle of the satellite is set to $90^{\circ}$.

\vspace*{-2mm}
\subsection{Performance Analysis}
Fig.~\ref{DR_EA} shows the data rate versus the satellite elevation angle for single- and two-layer backhaul across different transmission bands. First, as the elevation angle increases from $0^{\circ}$ to $90^{\circ}$, the data rate increases for all schemes due to the shorter and more direct propagation path, which reduces path loss and atmospheric losses. Second, multiband transmission consistently outperforms all single-band schemes for single- and two-layer backhaul, highlighting the benefit of bandwidth aggregation and band diversity. Among the single-band options, \gls{THz} achieves the highest data rate, while mmWave provides the lowest, reflecting their respective bandwidth and propagation characteristics. At low elevation angles, \gls{THz} performs close to multiband since it dominates the aggregated rate when all bands experience severe long-distance attenuation.

Fig.~\ref{DR_MOLEC} depicts the data rate as a function of the molecular absorption coefficient, $k(f)$, for single- and two-layer backhaul under multiband and single-band transmission. As $k(f)$ increases, the data rate decreases for all schemes that rely on \gls{THz} links, reflecting the strong sensitivity of \gls{THz} transmission to molecular absorption. The two-layer multiband backhaul consistently achieves the highest data rate across all values of $k(f)$, highlighting the combined benefit of band diversity and \gls{HAP}-assisted relaying. In contrast, the performance of the single-layer multiband and THz backhaul degrades rapidly with increasing $k(f)$ and falls below that of two-layer \gls{FSO} and two-layer mmWave schemes since the data rate is dominated by the severely attenuated \gls{THz} link under strong molecular absorption.

 \begin{figure}[!t]
    \centering
    \includegraphics[width=0.7\linewidth]{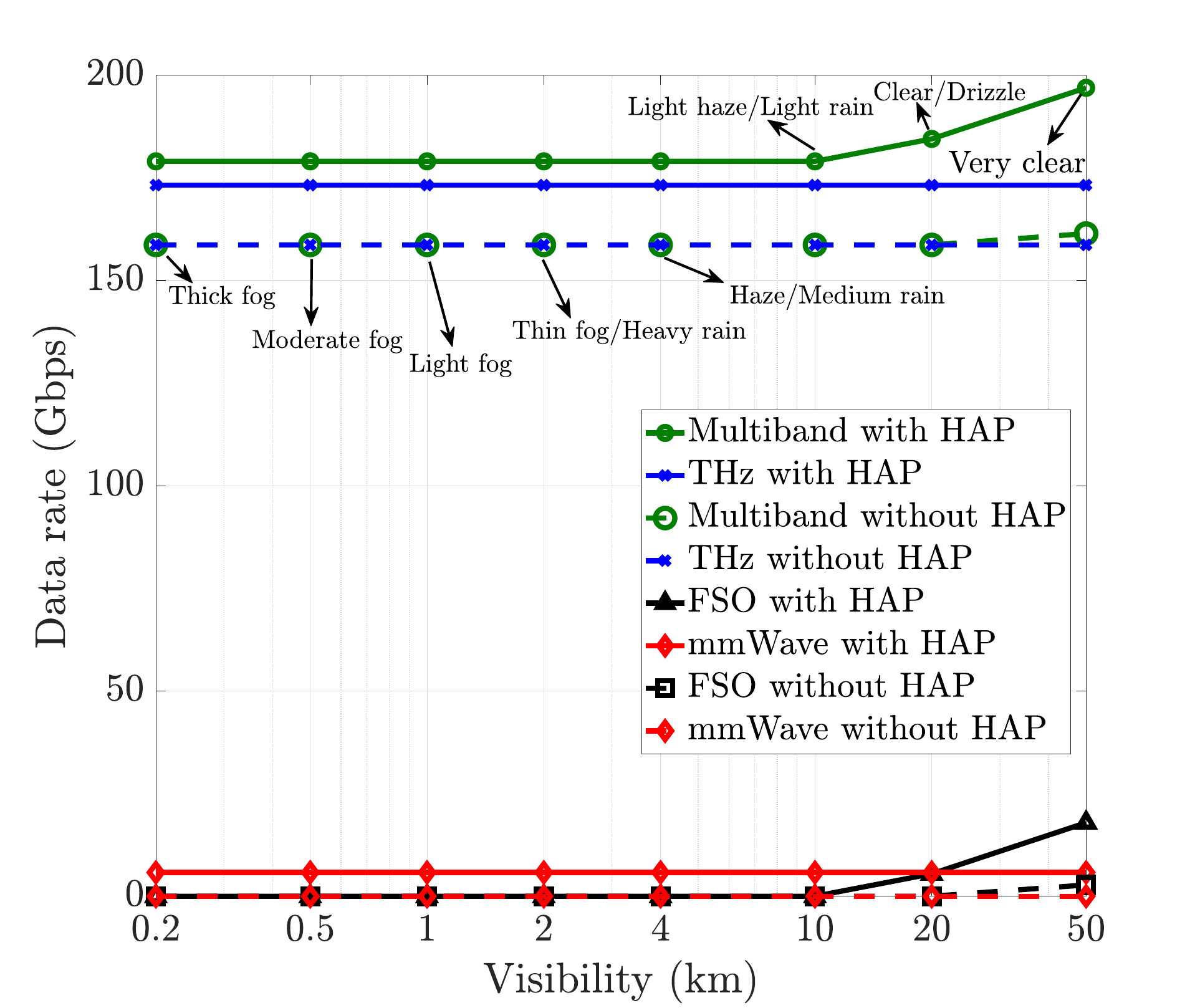}
    \vspace{-2mm}
    \caption{Achievable data rate versus visibility.}
    \label{mbweather}
    \vspace{-3mm}
\end{figure}

Fig.~\ref{resm3} shows the data rate versus the distance from the ground for single- and two-layer backhaul configurations. The distance axis roughly maps to node types: terrestrial receivers ($\sim$0-1 km), aerial platforms such as \glspl{UAV} and \glspl{HAP} ($\sim$1-50 km), and spaceborne nodes like LEO satellites and inter-satellite links (>160 km). As the distance increases, the achievable data rate of the single-layer multiband and \gls{THz} backhaul increases, while that of the two-layer configurations slightly decreases. This contrasting behavior arises from the different bottlenecks in the two architectures. In the single-layer backhaul, the path gain improves as the receiver moves farther from the ground toward the satellite, leading to a higher data rate. In contrast, in the two-layer backhaul, the end-to-end rate is limited by the weaker of the \gls{S2A} and \gls{A2T} links, causing a gradual performance decline as the overall link length increases. Moreover, the two-layer multiband and THz backhaul outperform their single-layer counterparts up to distances of approximately 200 km and 100 km, respectively. Beyond these crossover distances, the benefit of the additional relay diminishes, and direct single-layer backhauling becomes more favorable. This figure emphasizes that there is no universally optimal backhaul configuration. Instead, optimal performance is distance-dependent, with \gls{HAP}-assisted relaying being advantageous for long-distance links, while direct single-layer backhauling is preferable for short and moderate ranges. 
Thus, it  is important to investigate the distance-aware backhaul configuration for \gls{mB-ISAT} networks.

To further validate the robustness of the proposed backhaul architectures, Fig.~\ref{mbweather} examines the achievable data rate under eight weather scenarios with varying attenuation levels representing realistic \gls{NTN} operating conditions. It can be observed that the two-layer multiband backhaul consistently achieves the highest data rate across all scenarios, outperforming single-band and single-layer alternatives, including THz-only transmission. In contrast, the data rate of the \gls{FSO} backhaul degrades severely under adverse weather, reflecting its strong sensitivity to fog, haze, and rain-induced attenuation. These results demonstrate that multiband transmission with HAP-assisted relaying provides a resilient backhaul solution capable of maintaining reliable connectivity under harsh atmospheric conditions.

\vspace*{-3mm}
\section{Conclusion and Future Work}
In this article, we investigated \gls{mB-ISAT} networks as a key enabler of ubiquitous and high-capacity connectivity for \gls{6G} and beyond. We reviewed recent advances in multiband wireless communications, \gls{ISAT} architectures, and backhauling solutions, and identified fundamental design challenges and emerging use cases for space-air-terrestrial integration. Through a detailed case study, we analyzed single- and two-layer multiband backhaul architectures and demonstrated that multiband aggregation and HAP-assisted relaying can significantly outperform conventional single-band backhauling, while revealing strong dependencies on elevation angle, distance, and channel impairments.  Looking ahead, several research directions are critical for advancing \gls{mB-ISAT} networks. These include the integration of quantum communications and computing for secure and scalable optimization, the joint design of multiband backhauling with extremely large antenna arrays, and the use of movable antennas and reconfigurable intelligent surfaces to mitigate blockage, interference, and beam misalignment in dynamic environments. In addition, the synergy between \gls{mB-ISAT} networks and advanced multiple access schemes is essential to support massive connectivity and heterogeneous \gls{QoS} requirements. Finally, the development of lightweight, distributed \gls{AI}/\gls{ML} frameworks and hybrid architectures for maritime and underwater communications will enable adaptive and scalable operation across space-air-ground-sea domains. Overall, advancing these directions is crucial for realizing intelligent, resilient, and globally inclusive \gls{mB-ISAT} networks, and for guiding future standardization and deployment of 6G non-terrestrial systems.

\vspace*{-2mm}
\section*{Acknowledgment}
The authors thank Prof. Dusit Niyato, Nanyang Technological University, Singapore, for his valuable inputs.

\vspace*{-2mm}
\bibliographystyle{IEEEtran}
\bibliography{Main.bib}

\vskip -2.5\baselineskip plus 0fil

\begin{IEEEbiographynophoto}{\textbf{Stanley T. Andeobu}} \hspace{0.01em} is a PhD student in the Department of Electrical and Computer Engineering at the University of Guelph, Canada. 
\end{IEEEbiographynophoto}

\vskip -2.5\baselineskip plus 0fil

\begin{IEEEbiographynophoto}{\textbf{Riley Brownsdon}} \hspace{0.01em} holds a Bachelor of Engineering from the University of Guelph, Canada. 
\end{IEEEbiographynophoto}

\vskip -2.5\baselineskip plus 0fil

\begin{IEEEbiographynophoto}{\textbf{Sylvester Aboagye}} \hspace{0.01em} [S'18, M'22] is an Assistant Professor at the University of Guelph, Canada. 
\end{IEEEbiographynophoto}

\vskip -2.5\baselineskip plus 0fil

\begin{IEEEbiographynophoto}{\textbf{Omar Maraqa}} \hspace{0.01em} is a Postdoctoral Researcher at McMaster University, Canada. 
\end{IEEEbiographynophoto}

\vskip -2.5\baselineskip plus 0fil

\begin{IEEEbiographynophoto}{\textbf{Telex M. N. Ngatched}} \hspace{0.01em} [M'05, SM'17] is an Associate Professor at McMaster University, Canada. 
\end{IEEEbiographynophoto}

\end{document}